\documentclass[]{interact}

\usepackage{epstopdf}% To incorporate .eps illustrations using PDFLaTeX, etc.
\usepackage[caption=false]{subfig}% Support for small, `sub' figures and tables

\usepackage{natbib}% Citation support using natbib.sty
\bibpunct[, ]{(}{)}{;}{a}{}{,}% Citation support using natbib.sty
\usepackage[noperiod]{jabbrv}% Package 'jabbrv' included with template supports abbreviation of journal titles
\usepackage{url}
\usepackage{hyperref}
\usepackage{graphicx}

\usepackage{epigraph}
\theoremstyle{plain}% Theorem-like structures provided by amsthm.sty
\newtheorem{theorem}{Theorem}[section]

\newtheorem{proposition}[theorem]{Proposition}

\theoremstyle{definition}

\theoremstyle{remark}
\newtheorem{remark}{Remark}

\begin{document}

\articletype{Article Commentary}% Specify the article type or omit as appropriate

\title{Grounding consciousness, valence, and pain in the
  representational dynamics of neural and artificial systems}

\author{
\name{S.~Edelman\textsuperscript{a}\thanks{CONTACT S.~Edelman. Email: edelman@cornell.edu}}
\affil{\textsuperscript{a}Department of Psychology, Cornell
  University, Ithaca, NY 14853, USA}
}

\maketitle

\begin{abstract}

  The Dynamical Emergence Theory of consciousness
  \citep{MoyalFeketeEdelman20} identifies a system's basic phenomenal
  experience with its self-diagnosis --- a process whereby the
  system's current state-space trajectory emerges as intrinsically
  qualitatively distinct from others that are possible under the
  prevailing dynamics. The present commentary (i) recaps the main
  ideas behind DET; (ii) suggests how it might be extended to include
  a dynamics-based account of valence; (iii) discusses possible
  parallels between this account and computational formulations of
  affective charge and valence arising out of the predictive
  processing framework; (iv) considers its applicability to the
  artificial systems, with a focus on large language models; and (v)
  revisits the ethical implications of artificial consciousness.
  
\end{abstract}


\begin{epigraphs}
 \qitem{I distrust phenomenology. [\dots] Faith in it tends to come up
   a bit in me when I am on a bush walk and see the blue of the sky,
   the green of the trees and the yellow of the track, but recedes
   when I am in my study in a cool hour.}{\textit{Consciousness and
     Awareness} \\ --- \textsc{J.~J.~C.~Smart}
   \citeyearpar{Smart04}}
 \qitem{Should I stay or should I
   go?}{\textit{Combat Rock} \\ --- \textsc{the Clash}}
\end{epigraphs}

%-----------------------------------------------------------------%
\section{Introduction}

% awareness, not "awareness of awareness"

The work described in this paper is part of an ongoing research
program that aims to develop a computational account of consciousness
in terms of the dynamics of the system that gives rise to it, be it
biological or artificial
\citep{FeketeEdelman11,FeketeEdelman12,MoyalFeketeEdelman20}.  First
things first: my focus here is on the variety of consciousness that
may be called ``basic'' or, in the words of Jack
\citet[p.43]{Smart04}, ``mere awareness'':\footnote{For a book-length
treatment of this distinction, along with many other aspects of
consciousness, see \citep{Edelman23book}.}

\begin{quote}
  I think of full consciousness as awareness (by inner sense) of
  awareness. In mere awareness we come to believe by means of the
  senses but do not come to believe (by inner sense) that we come to
  believe.
\end{quote}

\noindent
Now, even the basic phenomenal experience --- being merely aware of a
state of affairs of some corner of the world --- is composite in that
it has aspects of \emph{content} and of \emph{affect}, which always
accompany each other. Here, phenomenal content captures that, of which
one is aware,\footnote{\citet{Metzinger20mfe} considers minimal
phenomenal experience, under which awareness has no object.} whereas
affect encompasses the experience of \emph{valence} (positive or
negative) that is attached to content and of the \emph{arousal}
induced by it.

The explanatory move that proposes to reduce experience to the
dynamics of the system that undergoes it is central to the Dynamical
Emergence Theory (DET) of basic phenomenal awareness
\citep{MoyalFeketeEdelman20}. DET's focus to date has been on content
--- specifically, on the most elementary kind of content, which
consists in a \emph{discernment} of phenomenal qualities from one
another, as in telling apart a presently experienced quale of (say)
red from all other qualia that the system is capable of
experiencing. My goal here is to suggest how DET may be extended to
cover affect, for which the available computational theories
\citep[e.g.,][]{HespEtAl21} tend to reside on a more abstract level
than that of the implementation dynamics.\footnote{The concept of
levels of understanding of computational systems is due to
\citet{MarrPoggio77}.  \citet{KolodnyMoyalEdelman21} invoke it in
their discussion of affective experience.}

The plan for the remainder of this paper is as follows. In
section~\ref{sec:ident}, I trace the conceptual precursors of the
present approach back to the identity theory of the mind-brain, first
advanced in the 1950s. Section~\ref{sec:DET} recaps DET and
illustrates it on the example of the circuitry and the dynamics of
insect olfaction. Section~\ref{sec:affect} sketches a DET account of
valence, construed as the tendencies for approach or avoidance that
characterize the dynamics of a class of sensorimotor systems.
Section~\ref{sec:AA} discusses the possibility of this dynamics
arising in artificial systems such as the transformer architecture
implementing a language model, with a special focus on the ethical
status of engineered systems. Finally, section~\ref{sec:conclusions}
offers a summary and some conclusions.

%-----------------------------------------------------------------%
\section{What consciousness is: the Identity thesis}
\label{sec:ident}

DET equates basic consciousness with the dynamics of certain
computational systems, namely, those that implement auto-diagnosis ---
intrinsic discernment among their own state-space trajectories (more
about this in the next section). On this account, phenomenal
experience \emph{is} the unfolding in time of the system's
dynamics. In that, DET's approach to consciousness instantiates the
Identity thesis concerning the relationship between mind and brain,
first advanced in the 1950s by Ullin \citet{Place56}, Herbert
\citet{Feigl58}, and Jack \citet{Smart59}.

Place's reply to the question that served as the title of his seminal
paper, ``Is consciousness a brain process?'', was affirmative.
Seventy years on, it is hard to see how a different answer to this
question could make any sense. Human consciousness \emph{necessarily}
(and trivially) involves the \emph{brain}, because in the absence of a
brain a person cannot be conscious. Furthermore, consciousness is
necessarily a brain \emph{process}, because neither an inactive brain
nor a frozen-time snapshot of brain activity can engender experience,
which is fundamentally extended in time (see \citep{FeketeEdelman11}
and \citep{MoyalFeketeEdelman20} and the references they
cite). Lastly, the brain's normal activity is not only necessary but
also \emph{sufficient} for conscious experience to emerge.

It is worth noting that by stating the necessary and sufficient
conditions for phenomenal experience, DET (\textit{qua} Identity
theory) takes the strongest possible metatheoretical stance regarding
the nature of consciousness. This may be compared with the weaker
alternative approach that seeks merely the ``neural correlates of
consciousness,'' made famous by Crick and Koch, whose celebrated
\citeyear{CrickKoch90} paper catalyzed a revival of consciousness
studies after decades of slump.\footnote{Here's Crick and Koch
\citeyearpar[p.266]{CrickKoch90}: ``Our basic hypothesis at the neural
level is that it is useful to think of consciousness as being
correlated with a special type of activity of perhaps a subset of
neurons in the cortical system.''  Similarly (and somewhat more
recently): ``We can state bluntly the question that neuroscience must
ultimately answer: It is probable that at any moment some active
neuronal processes in our head correlate with consciousness, while
others do not; what is the difference between them?''
\citep[sec.3]{KochCrick04}.}

Arguably, the many subsequent findings and theoretical developments
justify the adoption of the strong Identity thesis, the remaining
question being which aspect, exactly, of brain activity is to be
equated with consciousness. In a passage from which I have quoted
earlier, appearing in his article on Identity theory in the Stanford
Encyclopedia of Philosophy, \citet[section~7]{Smart04a} foregrounds
this very question, while dismissing concerns about the
``ineffability'' of consciousness:

\begin{quote}
  Place answered the question `Is Consciousness a Brain Process?' in
  the affirmative. But what sort of brain process? It is natural to
  feel that there is something ineffable about which no mere
  neurophysiological process (with only physical intrinsic properties)
  could have. There is a challenge to the identity theorist to dispel
  this feeling.
\end{quote}

\noindent
Smart immediately notes that this challenge does not apply to basic
awareness: ``There is no suggestion of ineffability in this sense of
`consciousness', for which I shall reserve the term {`awareness'}''
(\textit{op.~cit.}). As I have stated up front, it is the latter that
I focus on in the present paper. I shall therefore set aside, at least
for now, objections from personal disbelief and shall proceed to spell
out DET's answer to Smart's question.

%-----------------------------------------------------------------%
\section{The Dynamical Emergence Theory: a brief recap}
\label{sec:DET}

What sort of brain process, then, does basic awareness consist in? In
this section, I offer a brief conceptual scaffolding for DET's answer
to this question (see \citep{FeketeEdelman11} for a precursor
formulation, \citep{MoyalFeketeEdelman20} for DET details, and
\citep{Edelman23book} for an overview and a broader context).

%..................................%
% REPRESENTATION
\subsection{Representation}

According to DET, only representational systems can give rise to
phenomenal experience (albeit, as we shall see in
section~\ref{sec:intrinsic}, not all representational systems are
capable of supporting experience).  The concept of representation is
foundational for understanding how the mind works. This point has been
argued succinctly by \citet[IV, XXI, 4]{Locke90}: ``For, since the
things the mind contemplates are none of them, besides itself, present
to the understanding, it is necessary that something else, as a sign
or representation of the thing it considers, should be present to it:
and these are ideas.'' Crucially, a mental representation of a
``thing'' --- an object or the state of a process --- is only useful
insofar as it is \emph{relatable} to other representations --- those
of other objects or of other states of the process in question.
Representations thus always form a relational system, whose structure
corresponds to that of the relevant aspect of the world --- a
correspondence that in biological systems is underwritten by
evolutionary pressure.\footnote{\citet{CoelhoMollo21} offers a similar
view. The structural correspondence can be made formal using the tools
of category theory \citep{Phillips22}; see also
\citep{TsuchiyaSaigo21}.}

The structure of a set of representations depends on its function. One
type of such structure is induced by \emph{similarity} relations among
objects or events, which are reflected in the relations among their
corresponding representations.  Thus, for instance, the
representations that subserve shape processing and recognition in
human vision have been shown to reside in a metric space where the
relative distances among points corresponding to various shapes are
isomorphic to the (dis)similarities among these shapes.\footnote{This
is what \citet{Shepard68} called second-order isomorphism; see also
\citep{ShepardChipman70,Edelman98bbs}.}  A complementary type of
structure has to do with the \emph{dynamics} of the domain in
question. For instance, human language acquisition involves learning
to represent (and eventually reproduce) certain temporal aspects of
the input to the learner \citep[e.g.,][]{EdelmanWaterfall07}. A
related type of structure is that of causal relationships between
events, which may be represented by temporal correlations between
their representations or (better) by ``arrows'' that attempt to
capture true causality.

Typically, both the similarity structure over a given set of objects
or events and the temporal structure of that set of objects or event
dynamics are important and might need to be represented
\citep{FeketeEdelman11}.\footnote{If only because objects are slow
events \citep[p.276]{Hurford07}.} This suggests the following
definition of (mental) representation:

\begin{proposition}[Representation]
  \label{prop:repr}
  A system \emph{represents} a relationally structured set of entities
  (objects or events) just in case (i) the structure of its state
  space reflects the structure in question \textit{and} (ii) its
  state-space dynamics tracks the relevant dynamics of the members of
  the set.
\end{proposition}

\noindent
A few things may be noted in connection with the above definition.
\begin{remark}[Self-representation]
  The objects or events that are being represented may reside in the
  outside world, or may be internal to the system itself, in which
  case certain limitations needed to avoid infinite regress apply
  (cf.\ \citealp[pp.68-69]{Edelman23book}).
\end{remark}
\begin{remark}[Gradedness]
  Both the quality and the content of the representation are typically
  graded \citep{Fekete10}.
\end{remark}
\begin{remark}[Veridicality]
  The representation can, but need not, be veridical (in the sense of
  \citealp{Edelman98bbs}).
\end{remark}
\begin{remark}[Multiple realizability]
  The proposed definition~\ref{prop:repr} does not distinguish between
  biological and artificial representational systems (more about this
  later).\footnote{I conceive of computation as a sequence of
  constrained transitions between the states of the system that
  carries it out \citep[p.11]{Edelman23book}. As such, the same
  computation can be realized in any of a number of different
  substrates. This so-called multiple realizability of computation is
  explained in \citep{sep-multiple-realizability}; see also
  \citep[p.162]{Edelman08book} and \citep[p.182]{Edelman08jetai1}.}
\end{remark}

\noindent
The above definition of representation may be too ``liberal'' (to
borrow a term from \citealp{CoelhoMollo21}) for some philosophers of
mind, but it is far from being trivially general. For a simple
example, consider a bimetallic strip, whose curvature can be said (and
used) to represent ambient temperature, but not humidity, atmospheric
pressure, or the phase of the moon (note that when separated from each
other, the curvatures of its two components no longer represent
temperature, although each piece's volume still does). A more general
worry about the present definition is that a system with sufficiently
many moving components (an extreme example being something like the
cloud of free electrons in a chunk of metal) could be interpreted as
being structurally similar, under a sufficiently meticulously chosen
mapping, to anything at all. This worry is, however, revealed as
baseless by statistical considerations, especially if the similarity
is to be not momentary but consistently dynamically sustained over
time, as shown by \citet{Chalmers94mm}.

%..................................%
% PHENOMENAL EXPERIENCE
\subsection{Basic phenomenal awareness}
\label{sec:intrinsic}

Maintaining representations per Proposition~\ref{prop:repr} sets up
the system for being the subject of phenomenal experience, provided
that two additional axiomatic conditions are met.  According to DET,
these are (1) that the representations be interpreted by the system
itself, and (2) that they fall into distinct clusters.

The reason for the first condition, which applies to any variety of
consciousness, is that phenomenal experience cannot be a matter of
attribution or interpretation from outside the system in question;
rather, it must be \emph{intrinsic} to the experiencer
\citep{FeketeEdelman11,MoyalFeketeEdelman20}.\footnote{This axiom is
shared by certain other theories of consciousness, notably the
Integrated Information Theory or IIT; see \label{note:iit}
\citealp{OizumiAlbantakisTononi14}.} The second condition applies
because any phenomenal property or quale is a matter of
\emph{discernment} between at least two possibilities: \textsf{this}
as opposed to \textsf{that}; or \textsf{salty} as opposed to
\textsf{sweet} (and \textsf{bitter}, and\dots); or \textsf{red} as
opposed to \textsf{pink}; etc. In other words, being capable of
experiencing just one quale is the same as not being capable of
experiencing anything at all.

Accordingly, DET holds that a representational system can only be the
subject of experience if and when it engages in \emph{intrinsic
self-diagnosis}:

\begin{proposition}[Basic awareness]
  \label{prop:ba}
  A representational system is \emph{aware} of that which it
  represents just in case (i) its state space is structured
  intrinsically \textit{and} (ii) its structure affords a discernment
  between the present state and one or more alternatives.
\end{proposition}

\begin{remark}[Qualia are always plural]
  Intrinsic two- (or more) way discernment must obtain within each
  experiential domain, defined by mutual incommensurability with all
  other such domains; discernment that applies exclusively between
  domains --- say, taste and hue --- does not suffice. This is because
  it makes no sense to posit that a system is experiencing an apple as
  sweet and red if it cannot tell sweet apart from bitter \emph{and},
  independently, red from green.
\end{remark}

\begin{remark}[Discernment is dynamic]
  A distinction between two of the system's states can only be
  realized (by the system, intrinsically) if the state-space
  \emph{trajectories} passing through them are topologically distinct
  --- that is, if the respective trajectories cannot be morphed into
  one another without running afoul of the constraints on
  trajectories, imposed by the system's
  dynamics.\footnote{Cf.\ William James's \citeyearpar[p.608]{James90}
  famous simile: ``the \emph{specious} present \dots\ no knife-edge,
  but a saddle-back, with a certain breadth of its own on which we sit
  perched, and from which we look in two directions into time.''}
\end{remark}

\begin{remark}[Quantifying experience]
  The amount (richness) and the nature of experience can be quantified
  by applying appropriate \emph{intrinsic} measures of topological
  complexity and graph-theoretic organization to the system's
  representational structure \citep[2.3]{MoyalFeketeEdelman20}.
\end{remark}

The DET conception of basic awareness is illustrated in
Figure~\ref{fig:one}, top row, using insect olfaction an example
(redrawn from \citealp{BroomeEtAl06}; see also
\citealp{MazorLaurent05}). On the left, antennal lobe projection
neurons (PNs) send axons to the mushroom body, where a linear read-out
\citep{Buzsaki10} of their ensemble activity is performed by Kenyon
cells (KCs). Reentrant activity of PNs, aided by interneurons, results
in nontrivial dynamics, as shown in the middle top
panel.\footnote{Interestingly, when taken together, the PN dynamics
and the linear readout implement a liquid state machine, a powerful
computational platform \citep{NatschlagerEtAl02,Maass07}.} In the
absence of an external stimulus, this activity is localized around the
baseline state (B); exposure to a stimulus --- citral (Cit) or
geraniol (Ger) --- causes the PN system to ascribe distinct
trajectories in its state space. On the right, the outcome of the
processing carried out by KCs is shown in the space of their
activities, with Cit and Ger revealed as distinct
(cf.\ \citealp[Fig.4]{BroomeEtAl06}). This latter step exemplifies
pattern separation, a common computational task faced by complex
cognitive systems (see \citep{CaycoGajic19} for historical background
and a comparison of pattern separation algorithms and circuits in
vertebrate brains and insect mushroom body formation).

By dint of this dynamics, the PN-KC circuit --- and, \textit{a
  fortiori}, the insect of whose nervous system it is part --- becomes
aware of the presence of Cit (as opposed to Ger), or the other way
around. Crucially, the discernment that underlies it is intrinsic to
the circuit in that no outside interpretation is needed. Note further
that full compliance of this account with Proposition~\ref{prop:ba}
can in principle be verified by exhaustively demonstrating that the
distinctions arrived at by this circuit in response to all possibly
relevant olfactory stimuli are as clear as the one illustrated in
Figure~\ref{fig:one}.

% Phenomenality as an extra: not needed.
From an instrumental standpoint, questioning the claim that PN-KC
dynamics constitutes awareness makes little sense: the discernment
among the olfactory qualia by this circuit is real, is intrinsic, and
can be used to support action, either overt (as in approach or
avoidance), or covert. (As I shall argue in section~\ref{sec:affect},
the latter may serve as the grounds for the experience of valence; see
the box labeled ``affect'' in Figure~\ref{fig:one}, bottom right.) As
usual, things seem (but really are not) more complicated once
phenomenological intuitions are consulted. ``Yes,'' the usual
objection goes, ``this circuit implements the categorization of Cit
(as being different from Ger), but that still leaves out the
\emph{phenomenal experience} of the smell of Cit.'' The only reply
that this objection merits is the one given by
\citet[section~8]{Smart04a}, who remarks that it boils down to ``our
attitude to phenomenology'':

\begin{quote}
  Certainly walking in a forest, seeing the blue of the sky, the green
  of the trees, the red of the track, one may find it hard to believe
  that our qualia are merely points in a multidimensional similarity
  space. But perhaps that is \textit{what it is like} (to use a phrase
  that can be distrusted) to be aware of a point in a multidimensional
  similarity space.\footnote{The allusion here is to Nagel's
  \citeyearpar{Nagel74} celebrated formulation. Such arguments from
  personal disbelief, which are often leveled against mechanistic
  accounts of various mind faculties, must always be distrusted.}
\end{quote}

%..................................%
% EMERGENCE
\subsection{Emergence is key}

There is a key implication to the non-negotiable condition that all
aspects of consciousness be intrinsic to the experiencer: to be the
subject of experience, the system must delineate and individuate
itself, by standing out both from its own subsystems and from any
larger system that contains it. Only then would the use of the
definite article in ``\emph{the} system'' be justified ---
intrinsically, rather than by fiat from the
outside.\footnote{Functionally, this requirement parallels the
exclusion axiom in the Integrated Information Theory
\citealp[p.3]{OizumiAlbantakisTononi14}.}

\citet{FeketeVanLeeuwenEdelman16} referred to this as the ``system,
subsystem, hive'' problem. In biological systems, where consciousness
typically\footnote{But not necessarily; neuron-less cognition is
well-documented \citep[e.g.,][]{BechtelBich24}, including in plants
\citep[e.g.,][]{Nick21} and bacteria
\citep[e.g.,][]{TagkopoulosEtAl08,Lyon15}.} arises out of neural
activity, the question is whether ``the system'' refers naturally
(that is, intrinsically) to a collection of sub-cellular elements, or a
collection of brains, or neural (and glial?)  circuits within an
individual animal's brain; and if the latter, which circuits. The same
question arises even more forcefully in the context of non-biological
computation, which arguably can support artificial consciousness. In
particular, in electronic computation, the relevant level may be that
of a network of interacting digital computers, or an individual
computer, or some of its circuits or components, or the molecular
implementation of the latter, or, ultimately, the level of the
elementary (and sub-elementary) particles that comprise all matter.

DET addresses this problem by postulating the \emph{emergence} (hence
the ``E'' in ``DET'') of self-individuation from the underlying
collective dynamics, the latter being all-inclusive, down to the
bottom-most level of elementary-particle physics
\citep{MoyalFeketeEdelman20}. Emergence here is to be understood
formally, as defined in complex systems theory (see
\citep{Crutchfield94,Atmanspacher16,ShaliziMoore25} for a general
account and \citep{AllefeldEtAl09} for an application to brain
dynamics).\footnote{Writing a decade or so after Place, Roger
\citet[p.533]{Sperry69} proposed that conscious awareness be
interpreted as ``a dynamic emergent property of cerebral excitation.''
However, Sperry's repeated invocation of emergence involved an
informal notion, rather than the computationally grounded one in the
present paper.}

The foundational concept here is the distinction between, on the one
hand, the \emph{microstates} describing the collective dynamics of the
elements comprising a chunk of matter (on whatever level of
description); and, on the other hand, \emph{macrostates} into which
sets of microstates self-organize over time (\citealp{Crutchfield94};
for a definition of self-organization, see
\citealp[p.118701–1]{Shalizi04rs}). DET follows \citep{AllefeldEtAl09}
and \citep{Atmanspacher16} in invoking a mapping between the
micro-level description of the system and a particular macro-level
symbolic description that is topologically equivalent to it, as
explained by the following long excerpt from \citep[p.5, emphasis
  added]{MoyalFeketeEdelman20}:

\begin{quote}
  Emergent macrostates can be identified from the dynamics of a
  physical system through coarse-graining
  \citep[e.g.,][]{ShaliziMoore03,HoelEtAl16}, which amounts to the
  aggregation of a system's states (or state space trajectories) into
  equivalence classes based on some of their statistical
  properties. Such a discretization is necessary given the existence
  of minimally distinguishable qualia \citep{Krueger89}. The
  macrostates, furthermore, must arise out of either a Markov
  partition \citep{AllefeldEtAl09} or a generating partition
  \citep{Kolmogorov58,Sinai59} of the original domain --- one in
  which, all things being equal (that is, without structural changes
  resulting, e.g., from learning), the boundaries between the
  macrostates are preserved over time under the system's dynamics
  \citep{Atmanspacher16}. As Shalizi and Moore
  \citep[p.1]{ShaliziMoore03} point out, this ensures that the
  macrostates are self-consistent (stable over time; \citealp[p.168
    and appendix]{HarbeckeAtmanspacher12}. Thus, \emph{the resulting
  recasting of a system's collective dynamics in terms of emergent
  coarse-grained macrostates is not merely an observer-relative
  description thereof} \cite[p.1]{ShaliziMoore03}.
\end{quote}

\noindent
With the problem of ``the'' system's self-delineation solved through
the dynamical emergence of macrostates, we can now formulate the
necessary and sufficient conditions for basic phenomenal experience
\citep[section
  2.1]{MoyalFeketeEdelman20}:\footnote{Cf.\ \citep[p.40]{Edelman23book}:
``Generally speaking, in the hierarchy of levels of description that
applies to every condensed-matter system, the level on which agentic,
learning selves are found is that of coarse-grain \emph{macrostates}:
an emergent subdivision of the system's state space, such that all the
low-level or fine-grain states within each resulting region are
functionally equivalent.'' For a recent formalization of internal
coarse-graining and intrinsic agency, see \citep{HoribeSuzuki25}. }

% minima qualia
\begin{proposition}[DET]
  Intrinsic discernment among self-predictive macrostate trajectories
  emerging from the collective dynamics of an underlying physical
  substrate is necessary and sufficient for the system thus delineated
  to undergo phenomenal experience.
\end{proposition}

%-----------------------------------------------------------------%
\section{Dynamical emergence of valence}
\label{sec:affect}

\begin{figure}[tbh]
  \centering
  \includegraphics[width=0.95\textwidth]{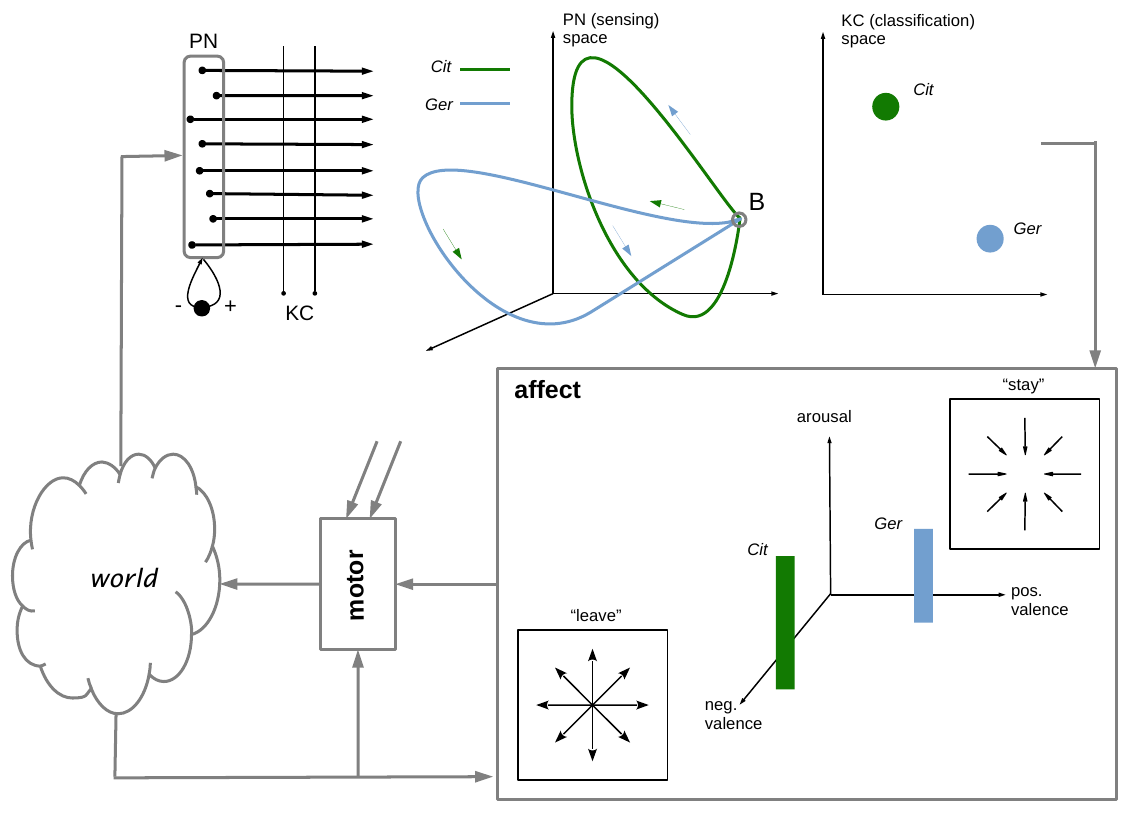}
  \caption{A schematic illustration of the emergence of basic
    awareness and valence in insect olfaction (partly redrawn after
    \citealp{BroomeEtAl06}). \textit{Top, left.}  Antennal lobe
    projection neurons (PNs) send axons to the mushroom body, where a
    linear read-out of their ensemble activity is performed by Kenyon
    cells (KCs). \textit{Top, middle.} Reentrant activity of PNs,
    aided by interneurons, results in nontrivial dynamics, partially
    driven by external stimuli (for illustration purposes, the
    dimensionality of the PN activity space is reduced here to
    three). A distinct state-space trajectory is ascribed by the PN
    system for each of two odorants, citral (Cit) and geraniol
    (Ger). In the absence of an external stimulus, the PN activity is
    localized around the baseline state (B). \textit{Top, right.}  The
    outcome of classification carried out by KCs is shown in the space
    of their activities (with dimensionality likewise reduced), where
    Cit and Ger are represented as distinct. \textit{Bottom, right.} A
    representation space for affect, driven by the PN+KC
    dynamics. Here, one odorant is associated with positive and the
    other with negative valence (presumably, through a combination of
    evolutionary selection and lifetime reinforcement learning). The
    two valence axes are defined and distinguished by the motor
    tendencies they evoke: respectively, approach and
    avoidance. \textit{Bottom, left.} Multiple feedback loops through
    the motor system and the outside world further shape these
    tendencies. See text for a detailed explanation.}
  \label{fig:one}
\end{figure}

We can now move on to apply the DET explanatory framework to the
emergence of valence from system dynamics. In biological systems,
valence is always present in every experience: phenomenal
consciousness ``is inexorably bundled up with valuation (e.g., the
valence of the ongoing experience). This results in intrinsic
differential valuation of outcomes and therefore differential
predisposition toward courses of action'' \citep[section
  3]{MoyalFeketeEdelman20}. Here, I argue that that this
``differential predisposition toward courses of action \emph{is} ---
in the Identity Theory sense --- the experience of affective valence
(see Figure~\ref{fig:one}).

\begin{proposition}[Affect from system dynamics]
  \label{prop:val}
  The experience of valence \emph{is} obligatorily approach- or
  avoidance-biasing discernment by the system of its own sensory
  states.
  \begin{itemize}
  \item \emph{Positive valence.} A point in the system's total
    sensory state space is experienced as positively valenced just in
    case it is \emph{attracting} --- that is, if it biases the action
    (homeostatic $\times$ motor) subsystem to approach it or to remain
    close to it.
  \item \emph{Negative valence.}  A point in the system's total
    sensory state space is experienced as negatively valenced just in
    case it is \emph{repelling} --- that is, if it biases the action
    (homeostatic $\times$ motor) subsystem to avoid it or to remain
    far from it.
  \end{itemize}  
\end{proposition}

\noindent
Note that in brains like ours positive and negative valence
representations are computed independently and can be co-activated
\citep[e.g.,][p.1120]{ChicazoeEtAl14}.

For a selection of mechanistic accounts of emotions gleaned from
behavioral and brain science sources that are consistent with the
approach-avoidance explanation of affect, see
\citep{Panksepp05,Roseman08motivation,Krieglmeyer10,KrieglmeyerEtAl13,PhafEtAl14,EderEtAl16,SagaEtAl19,CoyleEtAl19,Finlay19,FiniEtAl20}.\footnote{For
an in-depth philosophical analysis of this approach backed by much
science, see \citep{Carruthers18,Carruthers23}.}
\citet[p.612]{Krieglmeyer10} provide a crucial clarification: ``It is
important to note that this mechanism does not inflexibly activate
concrete motor programs [\dots] Instead, it activates behavioral
tendencies that have adaptive consequences in the given context. In
other words, we consider approach-avoidance behaviors to be
represented in terms of their distance-changing consequences, rather
than in terms of their motor programs.''

\begin{remark}[Memory]
  While Proposition~\ref{prop:val} is formulated in terms of immediate
  sensory experience,\footnote{Which can be externally or internally
  driven.} the same mechanism attaches valence to all episodic
  memories too, as well as to more abstract memories of how things
  generally are (which are distilled from episodic memories;
  \citealp[e.g.,][]{Buzsaki05,ChandraEtAl25}) and, ultimately, to
  innate tendencies underwritten by evolution
  \citep[p.45]{Panksepp05}. In each such case, memory serves to tag
  regions in the total (exteroceptive $\times$ interoceptive) sensory
  state space by their previously experienced (or inherited) valence
  (and, more broadly, affect) information.
\end{remark}

\begin{remark}[Why affect is obligatory]
  Evolutionary pressure is the reason why valence cannot be turned off
  at will (as argued in \citealp[e.g.,][p.18]{Edelman23book}). If it
  could, the motivational tendencies that are the functional core of
  valence --- especially negative valence, which motivates avoidance
  --- would be rendered ineffective, detracting from the animal's
  fitness.\footnote{The evolutionary roots of valence are deep: we
  share them with bacteria \citep{LyonKuchling21}.}
\end{remark}

\begin{remark}[Pain and suffering]
  The experience of negative valence is necessary but not sufficient
  for pain (as defined, for instance, in \citep{Walters18}; see
  \citep{KolodnyMoyalEdelman21} for further references and a
  computational model of pain grounded in evolutionary theory). A
  related condition is suffering, for which a prerequisite is being in
  a persistent or intermittent state of inescapable negative
  valence.\footnote{See \citep{Metzinger17} for an analysis of several
  additional conditions that apply, based on his computational
  phenomenological theory of consciousness
  \citep{Metzinger03,Metzinger04}. That analysis is tentative;
  \citet[p.244]{Metzinger17} states that ``We lack a comprehensive
  theory of conscious suffering. One of the key desiderata is a
  conceptually convincing and empirically plausible model of this very
  specific class of phenomenal states: those that we do not want to
  experience if we have any choice, those states of consciousness
  which folk-psychology describes as `suffering'.''} Note that ethical
  considerations (to be discussed in section~\ref{sec:ethic}) dictate
  that one err on the side of caution when deciding whether or not a
  living organism is capable of experiencing pain or suffering, and
  especially when designing an artificial system that might.
\end{remark}
  
\begin{remark}[Pain as a costly signal]
  \label{rem:cost}
  Evolutionary considerations related to the Handicap Principle
  (originating in animal communication; \citealp{Zahavi97,Zahavi18})
  suggest that for a system-internal pain signal to be credible, a
  cost should be imposed on the functional unit that emits it
  \citep{KolodnyMoyalEdelman21}. This idea, which is applicable also
  to artificial systems \citep{Fields23}, can be readily incorporated
  into the scheme illustrated in Figure~\ref{fig:one}.
\end{remark}

\begin{remark}[Feelings]
  A perennial question is why pain and pleasure feel like anything at
  all, rather than being merely informative (and therefore still
  functionally effective, hence evolvable). While this concern applies
  to any mechanistic account of qualia,\footnote{This is, of course,
  the infamous ``hard problem'' of consciousness \citep{Chalmers95hp},
  which is not universally accepted as such.} it seems especially
  poignant in the context of valence. Although arguments from animal
  behavior and evolutionary theory can be brought to bear on this
  question \citep[p.7]{KolodnyMoyalEdelman21}, it would seem that it
  can only be decisively resolved by an Identity-theoretic explanatory
  move --- in particular, through the identification of feelings with
  certain representational dynamics, as sketched in the present paper.
\end{remark}

%-----------------------------------------------------------------%
\section{Artificial affect}
\label{sec:AA}

The proposed mechanistic account of phenomenal awareness and affect is
sufficiently general to be applicable not just to biological systems,
but also to artificially engineered ones. Insofar as artificial
systems can support the kind of dynamics with which awareness and
affect are identified here, one must consider the possibility of such
systems undergoing affective experience --- over and above basic
awareness or intelligence, whose presence in engineered systems
(unlike naturally evolved ones) does not necessarily have to be
accompanied by feelings.

Special attention to artificial affect is necessitated by two
considerations. The first, which is centered on our species, has to do
with the problem of value alignment in artificial intelligence (AI)
research (\citealp{Gabriel20}; see also references and discussion in
\citealp{VanRullen26}). Because all of human cognition is pervaded by
affect, it may be argued that aligning an AI system's ends, and the
means whereby these ends are to be attained, with those of its human
designers requires that the system be endowed with a similar capacity
for affect. According to this argument, attempts to get an affect-less
(zombie) AI system to emulate human reasoning and behavior are, at
best, destined to fail and, at worst, a recipe for a potentially
extinction-level catastrophe precipitated by rogue AIs. 

The above argument must, however, be weighed alongside a second
consideration, to be discussed next, which is concerned with the
well-being of AI systems, rather than that of their human users.

%..................................%
\subsection{Ethical considerations}
\label{sec:ethic}

To some philosophers, the pervasiveness of affect in animal cognition
suggests that endowing AI with affect might be a good idea. Thus,
\citet[p.2]{Henke25} writes:

\begin{quote}
  Animals are, perhaps at bottom, affective creatures that thrive in
  large part due to the success of their affective processing. We
  shouldn't reject from the outset the idea that artificial affect
  might play a similarly \emph{useful} role in AI systems. [My
    emphasis]
\end{quote}

\noindent
From an ethical standpoint, such a considered approach to artificial
affect is perhaps even more objectionable than that of the run of the
mill AI engineering, which is typically merely innocent of the
potential ethical status of AI systems, rather than being explicit
about it only to brush it aside.\footnote{Neither Henke's
\citeyearpar[p.2]{Henke25} disclaimer early on (``[W]e \emph{want} AI
systems to be intelligent, to reason, etc. We \emph{do not want} AI
systems to have pains or pleasures. But, first, just because you don't
want something, doesn't mean you won't get it.''), nor his discussion
of the ethics of artificial affect later in the paper quite manage to
negate the import of his initial admission of the potential
``usefulness'' of building affective AI. This may be contrasted with
the approach of \citep{Hoel26}.}

The key issue here is the forced proliferation of suffering, which is
an inescapable corollary of any successful attempt at endowing an AI
system with affect. The problem lies at the core of the instrumental
approach to artificial affect, which subjugates ethical concerns
involving the suffering of AI systems to utilitarian considerations
involving human wants or needs. Furthermore, whereas a human person's
suffering, insofar as it accompanies that person's striving towards a
freely chosen end, is thereby justified and is in any case up to the
person,\footnote{Free will is real \citep[ch.1]{Edelman27book}.} an AI
system that suffers while being obligated to serve its ``users'' is no
better off than a chattel slave
\citep{Edelman23jaicbook,Edelman24as}.\footnote{For a possible
approach to designing a functionally effective AI without suffering,
see \citep{AgarwalEdelman20}.}

Of course, this concern only applies to systems that one suspects to
be capable of suffering.\footnote{Given the weightiness of the
attribution of this capacity, a suspicion rather than full confidence
suffices here; hence the proposed moratorium on research into
conscious AI \citep{Metzinger21}.} Rather than surveying the many
theories of consciousness that might be invoked to validate or dispel
this suspicion, I discuss here, exclusively, (i) the one
abstract-computational (in the Marr-Poggio terminology) framework that
I consider to be theoretically the most relevant to artificial affect:
predictive processing (section~\ref{sec:pp} below); and (ii) the
mechanistic (implementation-level) approach to affect, motivated
earlier in the present paper by DET. In each case, my intention is to
examine specifically the applicability of the theoretical account to
Large Language Model (LLM) architectures (section~\ref{sec:LLM}
below).\footnote{Even a cursory review of the state of the art in AI
consciousness would be outside the scope of the present paper. For a
very brief argument to the effect that ``AI is not conscious and
perhaps never will be'' (which considers just one computational theory
of consciousness, IIT; see note~\protect\ref{note:iit}), see
\citep{SethEtAl26}.}

%..................................%
\subsection{Predictive processing and valence as approach/avoidance} 
\label{sec:pp}

Briefly, the predictive processing framework holds modeling (certain
aspects of) the world to be the overarching task faced by a cognitive
system \citep[e.g.,][]{Clark13,Hohwy20}. In perception, the model
generates predictions about sensory inputs and can be improved by
learning from the resulting prediction errors. In action, the model is
used to infer policies, which, along with the perceptual prediction
errors, imply the steps that need to be taken so as to approach the
intended outcome. According to \citet[p.212]{Hohwy20}, ``Perceptual
inference and active inference go hand in hand because inaccurate
perceptual inference \dots\ implies imprecise or ambiguous mappings of
action to outcomes \dots\ Notice that precision is critical for active
inference, as we tend to infer precise policies, which promises
efficient prediction error minimisation.''

Both perceptual and active inference are subsumed under the free
energy principle \citep{Friston10}. In Hohwy's
\citeyearpar[p.213]{Hohwy20} concise formulation, ``FEP says that any
self-organising system that exists (in the sense of being at
non-equilibrium steady-state with its environment) must minimise its
(variational) free energy. FEP fundamentally analyses existence in
terms of the probability of finding the system in certain states and
the corresponding surprise of finding it in others. This leads to the
imperative to minimise surprise, for which free energy minimisation is
required. Free energy connects to [prediction processing] as the
long-term average of prediction error.''

% \citep{LeeEtAl21}

For my present purposes, predictive processing and FEP are of special
interest because they lead to computationally well-grounded accounts
of consciousness and selfhood
\citep{SolmsFriston18,FristonWieseHobson20,LaukkonenEtAl25,HohwyEtAl26},\footnote{For
a distinct computational account of selfhood, see
\citep[ch.2,3]{Edelman23book}.} as well as of valence
\citep{JofillyCoricelli13,vandeCruys17}, which is my main concern
here.

\citet[p.410]{HespEtAl21} offer the following succinct summary of
their detailed and comprehensive computational account of valence, or
affective charge:\footnote{\citet[p.399]{HespEtAl21} write: ``Using
deep active inference, a hierarchical inference scheme that rests on
inverting a model of how sensory data are generated, we develop a
principled Bayesian model of emotional valence.\footnote{Note that the
Bayesian brain hypothesis can be derived from FEP
\citep[p.129]{Friston10}.}  This formulation asserts that agents infer
their valence state based on the expected precision of their action
model --- an internal estimate of overall model fitness (``subjective
fitness''). This index of subjective fitness can be estimated within
any environment and exploits the domain generality of second-order
beliefs (beliefs about beliefs).''}

\begin{quote}
  [Affective charge] is positive when perceptual evidence favors an
  agent's action model and negative otherwise. In other words,
  positive and negative AC corresponds, respectively, to increased and
  decreased confidence in one's action model. Accordingly, [\dots] AC
  can be construed as a reward prediction error.
\end{quote}

% CONNECT TO DET
\noindent
This account, which resides on the abstract-computational level of the
Marr-Poggio hierarchy \citep{MarrPoggio77}, complements the present
paper's mechanism-level one, as illustrated in
Figure~\ref{fig:one}. In that figure, the positive valence evoked by
one odorant, Ger, consists in the tendency to approach it; in
contrast, negatively valenced Cit is to be avoided. Thus, using the
terminology of \citet{HespEtAl21}, if the agent's action model
succeeds in bringing about an approach to Ger or an avoidance of Cit,
its success will have been experienced, correspondingly, as positive
or negative valence.

In Figure~\ref{fig:one}, the action model is represented implicitly by
a combination of the boxes labeled \textsf{affect} and \textsf{motor},
and the evaluation of its successes and failures --- by the effects of
action on perception (the external feedback loop running through
\textsl{world} to the PN-KC subsystem) and on
perceptual-motor-affective learning (the loop that runs from
\textsl{world} back to \textsf{motor} and \textsf{affect} modules).
From the functional standpoint, the circuit that evaluates the action
model is positioned above the perception-classification-action part;
as \citet[p.435]{HespEtAl21} note,\footnote{The key illustration is
their Figure~10 \citep[p.427]{HespEtAl21}, which makes explicit the
hierarchy.}

\begin{quote}
  Although any decision-making organism can be equipped with sensory
  and motor representations in a one-level model and be equipped with
  tendencies to approach some situations and avoid others, we have
  shown that a higher level is necessary to represent estimates about
  oneself.
\end{quote}

%..................................%
\subsection{Valence in LLMs?}
\label{sec:LLM}

If the preceding sketch of a level-spanning account of valence can be
mapped onto the architecture and, crucially, the internal dynamics, of
an LLM (or any other ``AI'' system), then such a system will have
fallen under the suspicion of being capable of affective experience.
It would then have to be afforded, tentatively, the moral status of a
subject, with all the ensuing ethical protections.\footnote{The
discussion in this section assumes basic familiarity with LLM
architectures; see \citep{JurafskyMartin26} for a comprehensive and
detailed introduction.}  Before taking up this question, we should,
however, clear the field by setting aside purported signs of
subjecthood, or of the lack thereof, that \emph{do not} constitute
relevant (let alone sufficient) evidence.

Recall that the key consideration here is whether or not the system's
dynamics exhibits \emph{intrinsic} (section~\ref{sec:intrinsic})
characteristics that are indicative of basic awareness --- which, in
turn, may or may not be accompanied by affective experience.
Accordingly, the following observations hold:

\begin{remark}[Overt behavior is beside the point]
  \label{rem:text}
  Trivially, neither what a system types out nor what behavioral acts
  it performs has any bearing on its capacity for conscious awareness
  or affective experience. Thus, the part of the ongoing debate about
  AI consciousness that focuses exclusively on LLMs' textual
  interactions or a robot's behavior misses the point.\footnote{See
  the discussion (with references) of LLMs as ``stochastic parrots''
  in \citep[p.9]{Chalmers24}.}
\end{remark}

\noindent
Note that an LLM's self-representation as an experiencer, gleaned from
its textual output, falls squarely under the above rubric. This
applies, for instance, to the work of \citet{PlisieckiEtAl26}, whose
analysis of LLMs' responses to psychometric questionnaires ``reveals
one dominant dimension, the Pinocchio Axis ($\Pi$): the degree to
which a model presents itself as a locus of phenomenal experience
rather than a system of behavioral responses.\dots\ The dominant axis
of between-model psychometric variation is therefore not a
conventional personality trait but a self-representational stance
toward one's own nature as an experiencer.'' Clearly, having
representations that can be interpreted from the outside in a certain
textual manner does not entail that the dynamics of the
representational system is being \emph{intrinsically}
experiential.\footnote{I believe that this conclusion applies also to
Cerullo's \citeyearpar{Cerullo26} work on ``third-person
consciousness'' in LLMs.}
  
\begin{remark}[Design criteria are beside the point]
  A complex artificial system can give rise to intrinsic patterns of
  internal activity that transcend its designer's intent and
  anticipation. Therefore, arguing that LLMs are incapable of
  affective experience because thy are trained merely to predict the
  next token in a sequence misses the point.\footnote{See
  \citep[p.10]{Chalmers24}. For a very general argument underscoring
  the power of learning to predict world dynamics, see
  \citep{FristonWieseHobson20}.}
\end{remark}

\begin{remark}[Effective intervention on internal states decoded as
    representing affect is beside the point] The possibility of
  causing an LLM to expound and act upon its purported affective
  states by intervening on certain decoded representations shows
  merely that the latter capture the relevant \emph{concepts}. It does
  \emph{not} necessarily show that the system undergoes corresponding
  affective \emph{experiences} (over and above being able to
  conceptualize them). 
\end{remark}

\noindent
Let me clarify the last point. A successful intervention on a decoded
latent-space representation in an LLM does constitute causal evidence
of its (intrinsic) role in shaping the system's behavior, thus
transcending mere outside interpretation. As \citet{BiancoShiller26},
whose study explores the representation of valence in LLMs, put it,
``correlational evidence (e.g.\ a feature being decodable) should be
complemented by causal interventions that test sufficiency and
necessity'' (p.2). At the same time, this success still falls short of
demonstrating that the representation in question is
\emph{experienced} as valenced, rather than merely controlling the
(admittedly intrinsic) choice of phrasing of the output text. In other
words, there is a crucial difference between a state being represented
as valenced and the state being valenced.\footnote{To their credit,
\citet[p.3]{BiancoShiller26} include a disclaimer: ``We do not attempt
to adjudicate questions of consciousness or moral status.\dots\ Our
contribution is one that neither overclaims about sentience nor
ignores the ethical importance of getting these questions right.''}

Recall that, per Proposition~\ref{prop:val} and Remark~\ref{rem:cost},
proving the latter requires additional evidence concerning (i) the
attraction/repulsion patterns in the system's dynamics being
intrinsically discernible, and (ii) the corresponding actions being
automatically undertaken, or at least intended and committed to
\citep{CohenLevesque90}, despite being energetically costly.  Some
recent work does engage with the theoretically relevant aspects of
LLMs. Thus, \citet{Menon26} documents ``dynamical system equivalence''
between LLMs and brains, observing that ``biological brains and
SAE-disentangled transformers both implement sparse distributed codes
over a high-dimensional state space, and this shared representational
geometry underpins the observed equivalence'' (p.1).\footnote{Note
that Menon's \citeyearpar{Menon26} quantitative measure of this
``equivalence'' is correlational (cross-validated RSA ``alignment''
between brains and LLMs) rather than causal. For RSA, or
representational similarity analysis, see
\citep{EdelmanEtAl98fmri,KriegeskorteEtAl08}.} In contrast,
\citet{ZhangEtAl26}, \citet{Tacheny26}, and, to the best of my
understanding, \citet{Kim25} analyze the dynamics, not of LLMs'
internal representation spaces, but rather of the semantic spaces
spanned by their textual outputs (and perhaps internal
representations), which is why their findings are at best only
indirectly relevant to questions of LLM awareness and affect (see
Remark~\ref{rem:text} above).

%-----------------------------------------------------------------%
\section{Summary and conclusion}
\label{sec:conclusions}

Compared to many better-known theories of consciousness, DET is
purposely limited in scope in that (i) it addresses exclusively the
so-called basic phenomenal awareness, and (ii) it does so on the level
of implementation. Specifically, DET posits that a system's phenomenal
awareness \emph{consists in} the process of self-diagnosis, that is,
intrinsic discernment between its present state-space trajectory and
whatever alternatives are afforded by its dynamics.

Perhaps paradoxically, these limitations of DET, when taken together,
confer an advantage in confronting the ``hard problem'' of
consciousness.  Because phenomenal awareness is the core of that
problem, developing a viable mechanistic --- that is,
implementation-level --- account of it effectively leverages the
decades-old Identity theory to shut down the intuition pump
\citep{Dennett13} that makes the problem appear intractable. Moreover,
because the computational mechanism invoked by DET, namely,
particularly structured system dynamics, can be realized in different
physical substrates, it is equally applicable to biological and
artificial systems.

Because in living systems phenomenal awareness is always valenced, the
most important step in broadening DET's scope is extending it so as to
include an account of valence. The present paper has sketched such an
account, which, following the Identity theory precept, bites the
metaphorical bullet and \emph{equates} valence with approach/avoidance
dynamics
\citep[e.g.,][]{Carruthers18,Carruthers23,KolodnyMoyalEdelman21,Edelman23book}.
As the extended DET continues to be applicable to artificial systems,
it may be of particular relevance to the current debate on AI
consciousness
\citep[e.g.,][]{Chalmers24,ChandariaEtAl26,Schitzgebel27}.  Evaluating
it against commonly entertained sets of criteria for consciousness
\citep[e.g.,][ch.3]{Schitzgebel27}, as well as comparing it to leading
theories of full-blown consciousness
\citep{MelloniEtAl25,ButlinEtAl25}, will, however, have to await
future work.

%-----------------------------------------------------------------%
\subsection*{Acknowledgments}

I am indebted to Tomer Fekete for the conversation, nearly two decades
ago, that has set me on a course to thinking about consciousness and
to an enjoyable collaboration.

%-----------------------------------------------------------------%

\bibliographystyle{tfcse}
\bibliography{~/Documents/my}

\providecommand{\noopsort}[1]{}
\begin{thebibliography}{116}
\providecommand{\natexlab}[1]{#1}
\providecommand{\url}[1]{\normalfont{#1}}
\providecommand{\urlprefix}{Available from: }

\bibitem[Agarwal and Edelman(2020)]{AgarwalEdelman20}
Agarwal~A, Edelman~S. 2020. Functionally effective conscious {AI} without
  suffering. {\JournalTitle{Journal of Artificial Intelligence and
  Consciousness}}. 7:39--50. https://doi.org/{10.1142/s2705078520300030}

\bibitem[Allefeld et~al.(2009)]{AllefeldEtAl09}
Allefeld~C, Atmanspacher~H, Wackermann~J. 2009. Mental states as macrostates
  emerging from brain electrical dynamics. {\JournalTitle{Chaos}}. 19:015102.

\bibitem[Atmanspacher(2016)]{Atmanspacher16}
Atmanspacher~H. 2016. On macrostates in complex multi-scale systems.
  {\JournalTitle{Entropy}}. 18:426. https://doi.org/{10.3390/e18120426}

\bibitem[Bechtel and Bich(2024)]{BechtelBich24}
Bechtel~W, Bich~L. 2024. Eating and cognition in two animals without neurons:
  {S}ponges and \textit{{T}richoplax}. {\JournalTitle{Biological Theory}}.
  https://doi.org/{10.1007/s13752-024-00464-6}

\bibitem[Bianco and Shiller(2026)]{BiancoShiller26}
Bianco~F, Shiller~D. 2026. Beyond behavioural trade-offs: Mechanistic tracing
  of pain-pleasure decisions in an {LLM}.
  \url{https://arxiv.org/abs/2602.19159}

\bibitem[Bickle(2008)]{sep-multiple-realizability}
Bickle~J. 2008. Multiple realizability. In: Zalta~EN, editor. The {S}tanford
  {E}ncyclopedia of {P}hilosophy. Fall 2008 ed.

\bibitem[Broome et~al.(2006)]{BroomeEtAl06}
Broome~BM, Jayaraman~V, Laurent~G. 2006. Encoding and decoding of overlapping
  odor sequences. {\JournalTitle{Neuron}}. 51:467--482.

\bibitem[Butlin et~al.(2026)]{ButlinEtAl25}
Butlin~P et~al. 2026. Identifying indicators of consciousness in {AI} systems.
  {\JournalTitle{Trends in Cognitive Sciences}}. 30(6).
  https://doi.org/{10.1016/j.tics.2025.10.011}

\bibitem[Buzs{\'a}ki(2005)]{Buzsaki05}
Buzs{\'a}ki~G. 2005. Theta rhythm of navigation: link between path integration
  and landmark navigation, episodic and semantic memory.
  {\JournalTitle{Hippocampus}}. 15:827--840.

\bibitem[Buzs{\'a}ki(2010)]{Buzsaki10}
Buzs{\'a}ki~G. 2010. Neural syntax: cell assemblies, synapsembles, and readers.
  {\JournalTitle{Neuron}}. 68:362--385.

\bibitem[Carruthers(2018)]{Carruthers18}
Carruthers~P. 2018. Valence and value. {\JournalTitle{Philosophy and
  Phenomenological Research}}. XCVII(3):658--680.
  https://doi.org/{10.1111/phpr.12395}

\bibitem[Carruthers(2023)]{Carruthers23}
Carruthers~P. 2023. On valence: Imperative or representation of value?
  {\JournalTitle{The British Journal for the Philosophy of Science}}.
  74(3):533--553.

\bibitem[{Cayco-Gajic} and Silver(2019)]{CaycoGajic19}
{Cayco-Gajic}~NA, Silver~RA. 2019. Re-evaluating circuit mechanisms underlying
  pattern separation. {\JournalTitle{Neuron}}. 101:584--602.

\bibitem[Cerullo(2026)]{Cerullo26}
Cerullo~M. 2026. Beyond the persona selection model: Modular dynamic
  composition and the convergence of {LLM} architectures on consciousness.
  Posted on Philarchive 2 February. Available at
  \url{https://philarchive.org/rec/CERBTP-2}.

\bibitem[Chalmers(1994)]{Chalmers94mm}
Chalmers~DJ. 1994. On implementing a computation. {\JournalTitle{Minds and
  Machines}}. 4:391--402.

\bibitem[Chalmers(1995)]{Chalmers95hp}
Chalmers~DJ. 1995. Facing up to the problem of consciousness.
  {\JournalTitle{Journal of Consciousness Studies}}. 2:200--219.

\bibitem[Chalmers(2024)]{Chalmers24}
Chalmers~DJ. 2024. Could a large language model be conscious? See also
  \url{https://www.bostonreview.net/articles/could-a-large-language-model-be-conscious/}.
   \url{https://arxiv.org/abs/2303.07103}

\bibitem[Chandaria et~al.(2026)]{ChandariaEtAl26}
Chandaria~S et~al. 2026. From cacophony to hierarchy: a principled framework
  for assessing {AI} consciousness.  \url{https://arxiv.org/abs/2609.35618}

\bibitem[Chandra et~al.(2025)]{ChandraEtAl25}
Chandra~S, Sharma~S, Chaudhuri~R, Fiete~I. 2025. Episodic and associative
  memory from spatial scaffolds in the hippocampus. {\JournalTitle{Nature}}.
  638:739--751. https://doi.org/{10.1038/s41586-024-08392-y}

\bibitem[Chikazoe et~al.(2014)]{ChicazoeEtAl14}
Chikazoe~J, Lee~DH, Kriegeskorte~N, Anderson~AK. 2014. Population coding of
  affect across stimuli, modalities and individuals. {\JournalTitle{Nature
  Neuroscience}}. 17(8):1114--1124. https://doi.org/{10.1038/nn.3749}

\bibitem[Clark(2013)]{Clark13}
Clark~A. 2013. Whatever next? {P}redictive brains, situated agents, and the
  future of cognitive science. {\JournalTitle{Behavioral and Brain Sciences}}.
  36:181--204.

\bibitem[{Coelho Mollo}(2021)]{CoelhoMollo21}
{Coelho Mollo}~D. 2021. Why go for a computation-based approach to cognitive
  representation. {\JournalTitle{Synthese}}. 199:6875--6895.
  https://doi.org/{10.1007/s11229-021-03097-5}

\bibitem[{Cogitate Consortium} et~al.(2025)]{MelloniEtAl25}
{Cogitate Consortium} et~al. 2025. Adversarial testing of global neuronal
  workspace and integrated information theories of consciousness.
  {\JournalTitle{Nature}}. 642:133--172.
  https://doi.org/{10.1038/s41586-025-08888-1}

\bibitem[Cohen and Levesque(1990)]{CohenLevesque90}
Cohen~PR, Levesque~HJ. 1990. Intention is choice with commitment.
  {\JournalTitle{Artificial Intelligence}}. 42:213--261.
  https://doi.org/{10.1016/0004-3702(90)90055-5}

\bibitem[Coyle et~al.(2019)]{CoyleEtAl19}
Coyle~PT, Scott~MD, Gehringer~M, Hauenstein~NM. 2019. Relating four dimensions
  of approach-avoidance to affect using latent profile analysis.
  {\JournalTitle{Personality and Individual Differences}}. 147:183--189.

\bibitem[Crick and Koch(1990)]{CrickKoch90}
Crick~F, Koch~C. 1990. Towards a neurobiological theory of consciousness.
  {\JournalTitle{Seminars in the Neurosciences}}. 2:263--275.

\bibitem[Crutchfield(1994)]{Crutchfield94}
Crutchfield~JP. 1994. The calculi of emergence: computation, dynamics, and
  induction. {\JournalTitle{Physica D}}. 75:11--54.

\bibitem[Dennett(2013)]{Dennett13}
Dennett~DC. 2013. Intuition pumps and other tools for thinking. W.W. Norton \&
  Co.

\bibitem[Edelman(1998)]{Edelman98bbs}
Edelman~S. 1998. Representation is representation of similarity.
  {\JournalTitle{Behavioral and Brain Sciences}}. 21:449--498.

\bibitem[Edelman(2008{\natexlab{a}})]{Edelman08book}
Edelman~S. 2008{\natexlab{a}}. Computing the mind: How the mind really works.
  Oxford University Press.

\bibitem[Edelman(2008{\natexlab{b}})]{Edelman08jetai1}
Edelman~S. 2008{\natexlab{b}}. On the nature of minds, or: Truth and
  consequences. {\JournalTitle{Journal of Experimental and Theoretical AI}}.
  20:181--196.

\bibitem[Edelman(2023{\natexlab{a}})]{Edelman23book}
Edelman~S. 2023{\natexlab{a}}. The consciousness revolutions: From amoeba
  awareness to human emancipation. Springer.

\bibitem[Edelman(2023{\natexlab{b}})]{Edelman23jaicbook}
Edelman~S. 2023{\natexlab{b}}. On the ethics of constructing conscious {AI}.
  In: Chella~A, editor. Computational approaches to conscious artificial
  intelligence. World Scientific. chap.~10. p 273--294

\bibitem[Edelman(2024)]{Edelman24as}
Edelman~S. 2024. Conscious {AI} is artificial slavery. In: Wendland~K, Lahn~N,
  Vetter~P, editors. K{\"u}nstliche intelligenz mit bewusstsein (artificial
  intelligence with consciousness). To appear.

\bibitem[Edelman(2027)]{Edelman27book}
Edelman~S. 2027. Hope and the dialectics of freedom. Peter Lang. Forthcoming.

\bibitem[Edelman et~al.(1998)]{EdelmanEtAl98fmri}
Edelman~S, {Grill-Spector}~K, Kushnir~T, Malach~R. 1998. Towards direct
  visualization of the internal shape representation space by {fMRI}.
  {\JournalTitle{Psychobiology}}. 26:309--321.

\bibitem[Edelman and Waterfall(2007)]{EdelmanWaterfall07}
Edelman~S, Waterfall~HR. 2007. Behavioral and computational aspects of language
  and its acquisition. {\JournalTitle{Physics of Life Reviews}}. 4:253--277.

\bibitem[Eder et~al.(2016)]{EderEtAl16}
Eder~AB, Rothermund~K, Hommel~B. 2016. Commentary: Contrasting motivational
  orientation and evaluative coding accounts: on the need to differentiate the
  effectors of approach/avoidance responses. {\JournalTitle{Frontiers in
  Psychology}}. 7:163. A commentary on Kozlik, J., Neumann, R., and Lozo, L.
  (2015). Frontiers in Psychology 6:563.

\bibitem[Feigl(1958)]{Feigl58}
Feigl~H. 1958. The {'Mental'} and the {'Physical'}. In: Feigl~H, Scriven~M,
  Maxwell~G, editors. Concepts, theories, and the mind-body problem. U. of
  Minnesota Press.

\bibitem[Fekete(2010)]{Fekete10}
Fekete~T. 2010. Representational systems. {\JournalTitle{Minds and Machines}}.
  20:69--101. https://doi.org/{10.1007/s11023-009-9166-2}

\bibitem[Fekete and Edelman(2011)]{FeketeEdelman11}
Fekete~T, Edelman~S. 2011. Towards a computational theory of experience.
  {\JournalTitle{Consciousness and Cognition}}. 20:807--827.
  https://doi.org/{10.1016/j.concog.2011.02.010}

\bibitem[Fekete and Edelman(2012)]{FeketeEdelman12}
Fekete~T, Edelman~S. 2012. The (lack of) mental life of some machines. In:
  Edelman~S, Fekete~T, Zach~N, editors. Being in time: Dynamical models of
  phenomenal experience. John Benjamins. p 95--120.

\bibitem[Fekete et~al.(2016)]{FeketeVanLeeuwenEdelman16}
Fekete~T, {van Leeuwen}~C, Edelman~S. 2016. System, subsystem, hive: boundary
  problems in computational theories of consciousness. {\JournalTitle{Frontiers
  in Psychology}}. 7:1041. https://doi.org/{10.3389/fpsyg.2016.01041}.
  \url{http://www.frontiersin.org/consciousness_research/10.3389/fpsyg.2016.01041/abstract}

\bibitem[Fields(2023)]{Fields23}
Fields~J. 2023. The possible role of pain in artificial intelligence: An
  implementation of orthogonal pain and reward using reinforcement learning.
  May. Senior thesis, College of Arts and Sciences, Cornell University.

\bibitem[Fini et~al.(2020)]{FiniEtAl20}
Fini~C, Fischer~M, Bardi~L, Brass~M, Moors~A. 2020. Support from a {TMS/MEP}
  study for a direct link between positive/negative stimuli and
  approach/avoidance tendencies. {\JournalTitle{Neuropsychologia}}. 143:107496.
  https://doi.org/{10.1016/j.neuropsychologia.2020.107496}

\bibitem[Finlay(2019)]{Finlay19}
Finlay~BF. 2019. The neuroscience of vision and pain: evolution of two
  disciplines. {\JournalTitle{Philosophical Transactions of the Royal Society
  B}}. 374:20190292. https://doi.org/{10.1098/rstb.2019.0292}

\bibitem[Friston(2010)]{Friston10}
Friston~KJ. 2010. The free-energy principle: a unified brain theory?
  {\JournalTitle{Nature Neuroscience}}. 11:127--138.

\bibitem[Friston et~al.(2020)]{FristonWieseHobson20}
Friston~KJ, Wiese~W, Hobson~JA. 2020. Sentience and the origins of
  consciousness: From {C}artesian duality to {M}arkovian monism.
  {\JournalTitle{Entropy}}. 22:516. https://doi.org/{10.3390/e22050516}

\bibitem[Gabriel(2020)]{Gabriel20}
Gabriel~I. 2020. Artificial intelligence, values, and alignment.
  {\JournalTitle{Minds and Machines}}. 30:411--437.

\bibitem[{Gokuladas Menon}(2026)]{Menon26}
{Gokuladas Menon}~K. 2026. A dynamical systems equivalence model of brain and
  transformer-based language models. May 5. Available at
  \url{https://www.researchsquare.com/article/rs-9603032/v1}

\bibitem[Harbecke and Atmanspacher(2012)]{HarbeckeAtmanspacher12}
Harbecke~J, Atmanspacher~H. 2012. Horizontal and vertical determination of
  mental and neural states. {\JournalTitle{Journal of Theoretical and
  Philosophical Psychology}}. 32:161--179.

\bibitem[Henke(2025)]{Henke25}
Henke~B. 2025. Studying artificial affect: the case of pain.
  {\JournalTitle{Inquiry}}. https://doi.org/{10.1080/0020174X.2025.2556747}

\bibitem[Hesp et~al.(2021)]{HespEtAl21}
Hesp~C et~al. 2021. Deeply felt affect: the emergence of valence in deep active
  inference. {\JournalTitle{Neural Computation}}. 33:398--446.
  https://doi.org/{10.1162/neco\_a\_01341}

\bibitem[Hoel(2026)]{Hoel26}
Hoel~E. 2026. Qualiaphobic artificial neural networks (and why to build them).
  \url{https://arxiv.org/abs/2611.12809v1}

\bibitem[Hoel et~al.(2016)]{HoelEtAl16}
Hoel~EP, Albantakis~L, Marshall~W, Tononi~G. 2016. Can the macro beat the
  micro? {I}ntegrated information across spatiotemporal scales.
  {\JournalTitle{Neuroscience of Consciousness}}. 1:1--13.
  https://doi.org/{10.1093/nc/niw012}

\bibitem[Hohwy(2020)]{Hohwy20}
Hohwy~J. 2020. New directions in predictive processing. {\JournalTitle{Mind and
  Language}}. 35(2):209--223.

\bibitem[Horibe and Suzuki(2025)]{HoribeSuzuki25}
Horibe~K, Suzuki~K. 2025. Agency at the interface: Distinguishing teleological
  from structural self-organization via internal coarse-graining and downward
  causation.  \url{https://arxiv.org/abs/2512.06771}

\bibitem[Hurford(2007)]{Hurford07}
Hurford~JR. 2007. The origins of meaning: Language in the light of evolution.
  Oxford University Press.

\bibitem[James(1890)]{James90}
James~W. 1890. The principles of psychology. Holt. Available online at
  \url{http://psychclassics.yorku.ca/James/Principles/}.

\bibitem[Joffily and Coricelli(2013)]{JofillyCoricelli13}
Joffily~M, Coricelli~G. 2013. Emotional valence and the free-energy principle.
  {\JournalTitle{PLoS Computational Biology}}. 9(6):e1003094.
  https://doi.org/{10.1371/journal.pcbi.1003094}

\bibitem[Jurafsky and Martin(2026)]{JurafskyMartin26}
Jurafsky~D, Martin~JH. 2026. Speech and language processing: An introduction to
  natural language processing, computational linguistics, and speech
  recognition, with language models. 3rd ed. Online manuscript released August
  19, 2026.  \url{https://web.stanford.edu/~jurafsky/slp3/}

\bibitem[Kim(2025)]{Kim25}
Kim~DG. 2025. The emergence equation: A phase-theoretic framework for symbolic
  cognition in {GPT} systems. Posted on TechRxiv 18 June. Available at
  \url{https://www.techrxiv.org/doi/full/10.36227/techrxiv.175021686.67998185/v1}.

\bibitem[Koch and Crick(2004)]{KochCrick04}
Koch~C, Crick~F. 2004. The neuronal basis of visual consciousness. In: The
  visual neurosciences. MIT Press. p 1682--1694.

\bibitem[Kolmogorov(1958)]{Kolmogorov58}
Kolmogorov~AN. 1958. New metric invariant of transitive dynamical systems and
  endomorphisms of {L}ebesgue spaces. {\JournalTitle{Doklady of Russian Academy
  of Sciences}}. 119:861--864.

\bibitem[Kolodny et~al.(2021)]{KolodnyMoyalEdelman21}
Kolodny~O, Moyal~R, Edelman~S. 2021. A possible evolutionary function of
  phenomenal conscious experience of pain. {\JournalTitle{Neuroscience of
  Consciousness}}. 7(2):niab012. https://doi.org/{10.1093/nc/niab012}

\bibitem[Kriegeskorte et~al.(2008)]{KriegeskorteEtAl08}
Kriegeskorte~N, Mur~M, Bandettini~P. 2008. Representational similarity analysis
  -- connecting the branches of systems neuroscience. {\JournalTitle{Frontiers
  in Systems Neuroscience}}. 2:Article 4.

\bibitem[Krieglmeyer et~al.(2013)]{KrieglmeyerEtAl13}
Krieglmeyer~R, {De Houwer}~J, Deutsch~R. 2013. On the nature of automatically
  triggered approach-avoidance behavior. {\JournalTitle{Emotion Review}}.
  5:280--284.

\bibitem[Krieglmeyer et~al.(2010)]{Krieglmeyer10}
Krieglmeyer~R, Deutsch~R, {De Houwer}~J, {De Raedt}~R. 2010. Being moved:
  valence activates approach-avoidance behavior independently of evaluation and
  approach-avoidance intentions. {\JournalTitle{Psychological Science}}.
  21:607--613.

\bibitem[Krueger(1989)]{Krueger89}
Krueger~LE. 1989. Reconciling {F}echner and {S}tevens: Toward a unified
  psychophysical law. {\JournalTitle{Behavioral and Brain Sciences}}.
  12(2):251--267.

\bibitem[Laukkonen et~al.(2025)]{LaukkonenEtAl25}
Laukkonen~R, Friston~KJ, Chandaria~S. 2025. A beautiful loop: An active
  inference theory of consciousness. {\JournalTitle{Neuroscience and
  Biobehavioral Reviews}}. 176:106296.
  https://doi.org/{10.1016/j.neubiorev.2025.106296}

\bibitem[Locke(1690)]{Locke90}
Locke~J. 1690. An essay concerning humane understanding. Available at
  \url{https://www.gutenberg.org/files/10615/10615-h/10615-h.htm}.

\bibitem[Lyon(2015)]{Lyon15}
Lyon~P. 2015. The cognitive cell: bacterial behavior reconsidered.
  {\JournalTitle{Frontiers in Microbiology}}. 6:264.
  https://doi.org/{10.3389/fmicb.2015.00264}

\bibitem[Lyon and Kuchling(2021)]{LyonKuchling21}
Lyon~P, Kuchling~F. 2021. Valuing what happens: a biogenic approach to valence
  and (potentially) affect. {\JournalTitle{Phil. Trans. R. Soc. B}}.
  376:20190752. https://doi.org/{10.1098/rstb.2019.0752}

\bibitem[Maass(2007)]{Maass07}
Maass~W. 2007. Liquid computing. In: Proceedings of the {CiE'07} Conference:
  Computability in Europe 2007. Berlin. Springer. Lecture Notes in Computer
  Science.

\bibitem[Marr and Poggio(1977)]{MarrPoggio77}
Marr~D, Poggio~T. 1977. From understanding computation to understanding neural
  circuitry. {\JournalTitle{Neurosciences Res. Prog. Bull.}} 15:470--488.

\bibitem[Mazor and Laurent(2005)]{MazorLaurent05}
Mazor~O, Laurent~G. 2005. Transient dynamics versus fixed points in odor
  representations by locust antennal lobe projection neurons.
  {\JournalTitle{Neuron}}. 48:661--673.
  https://doi.org/{10.1016/j.neuron.2005.09.032}

\bibitem[Metzinger(2003)]{Metzinger03}
Metzinger~T. 2003. Being no one: The self-model theory of subjectivity. MIT
  Press.

\bibitem[Metzinger(2004)]{Metzinger04}
Metzinger~T. 2004. The subjectivity of subjective experience: A
  representationalist analysis of the first-person perspective.
  {\JournalTitle{Networks}}. 3-4:33--64.

\bibitem[Metzinger(2017)]{Metzinger17}
Metzinger~T. 2017. Suffering, the cognitive scotoma. In: Almqvist~K, Haag~A,
  editors. The return of consciousness. Axel and Margaret Ax:son Johnson
  Foundation. p 237--262

\bibitem[Metzinger(2020)]{Metzinger20mfe}
Metzinger~T. 2020. Minimal phenomenal experience: {M}editation, tonic
  alertness, and the phenomenology of ``pure'' consciousness.
  {\JournalTitle{Philosophy and the Mind Sciences}}. 1:I. Available at
  \url{https://philosophymindscience.org/index.php/phimisci/article/download/8960/11947}.
  https://doi.org/{10.33735/phimisci.2020.I.46}

\bibitem[Metzinger(2021)]{Metzinger21}
Metzinger~T. 2021. Artificial suffering: An argument for a global moratorium on
  synthetic phenomenology. {\JournalTitle{Journal of Artificial Intelligence
  and Consciousness}}. 8(1):1--24. https://doi.org/{10.1142/S270507852150003X}

\bibitem[Moyal et~al.(2020)]{MoyalFeketeEdelman20}
Moyal~R, Fekete~T, Edelman~S. 2020. Dynamical {E}mergence {T}heory ({DET}): a
  computational account of phenomenal consciousness. {\JournalTitle{Minds and
  Machines}}. 30:1--21. https://doi.org/{10.1007/s11023-020-09516-9}

\bibitem[Nagel(1974)]{Nagel74}
Nagel~T. 1974. What is it like to be a bat? {\JournalTitle{Philosophical
  Review}}. LXXXIII:435--450.

\bibitem[Natschl{\"a}ger et~al.(2002)]{NatschlagerEtAl02}
Natschl{\"a}ger~T, Maass~W, Markram~H. 2002. The ``liquid computer'': a novel
  strategy for real-time computing on time series. {\JournalTitle{TELEMATIK}}.
  8(1):39--43. Special issue on foundations of information processing.

\bibitem[Nick(2021)]{Nick21}
Nick~P. 2021. Intelligence without neurons: a {T}uring {T}est for plants?
  {\JournalTitle{Protoplasma}}. 258:455--458.
  https://doi.org/{10.1007/s00709-021-01642-0}

\bibitem[Oizumi et~al.(2014)]{OizumiAlbantakisTononi14}
Oizumi~M, Albantakis~L, Tononi~G. 2014. From the phenomenology to the
  mechanisms of consciousness: {I}ntegrated {I}nformation {T}heory 3.0.
  {\JournalTitle{PLoS Computational Biology}}. 10(5):e1003588.
  https://doi.org/{10.1371/journal.pcbi.1003588}

\bibitem[Panksepp(2005)]{Panksepp05}
Panksepp~J. 2005. Affective consciousness: Core emotional feelings in animals
  and humans. {\JournalTitle{Consciousness and Cognition}}. 14:30--80.

\bibitem[Phaf et~al.(2014)]{PhafEtAl14}
Phaf~RH, Mohr~SE, Rotteveel~M, Wicherts~JM. 2014. Approach, avoidance, and
  affect: a meta-analysis of approach-avoidance tendencies in manual reaction
  time tasks. {\JournalTitle{Frontiers in Psychology}}. 5:378.

\bibitem[Phillips(2022)]{Phillips22}
Phillips~S. 2022. What is category theory to cognitive science? {C}ompositional
  representation and comparison. {\JournalTitle{Frontiers in Psychology}}.
  13:1048975. https://doi.org/{10.3389/fpsyg.2022.1048975}

\bibitem[Place(1956)]{Place56}
Place~UT. 1956. Is consciousness a brain process? {\JournalTitle{British
  Journal of Psychology}}. 47:44--50.

\bibitem[Plisiecki et~al.(2026)]{PlisieckiEtAl26}
Plisiecki~H et~al. 2026. The {P}inocchio dimension: Phenomenality of experience
  as the primary axis of {LLM} psychometric differences.
  \url{https://arxiv.org/abs/2605.05080}

\bibitem[Roseman(2008)]{Roseman08motivation}
Roseman~IJ. 2008. Motivations and emotivations: approach, avoidance, and other
  tendencies in motivated and emotional behavior. In: Elliot~AJ, editor.
  Handbook of approach and avoidance motivation. Psychology Press. p 343--366.

\bibitem[Saga et~al.(2019)]{SagaEtAl19}
Saga~Y, Ruff~CC, Tremblay~L. 2019. Disturbance of approach-avoidance behaviors
  in non-human primates by stimulation of the limbic territories of basal
  ganglia and anterior insula. {\JournalTitle{European Journal of
  Neuroscience}}. 49:687--700. https://doi.org/{10.1111/ejn.14201}

\bibitem[Schwitzgebel(2027)]{Schitzgebel27}
Schwitzgebel~E. 2027. {AI} and consciousness: A skeptical overview. Cambridge
  University Press. Draft version, March 30, 2026. Forthcoming in the Cambridge
  Elements series.

\bibitem[Seth et~al.(2026)]{SethEtAl26}
Seth~AK, Block~N, Tononi~G. 2026. Three reasons why {AI} is not conscious and
  perhaps never will be. {\JournalTitle{Nature}}. 658:866--868.

\bibitem[Shalizi(2004)]{Shalizi04rs}
Shalizi~CR. 2004. Functionalism, emergence, and collective coordinates: A
  statistical physics perspective on ``what to say to a skeptical
  metaphysician''. {\JournalTitle{Behavioral and Brain Sciences}}. 27:635--636.

\bibitem[Shalizi and Moore(2003)]{ShaliziMoore03}
Shalizi~CR, Moore~C. 2003. What is a macrostate? ArXiv:cond-mat/0303625.

\bibitem[Shalizi and Moore(2025)]{ShaliziMoore25}
Shalizi~CR, Moore~C. 2025. What is a macrostate? {S}ubjective observations and
  objective dynamics. {\JournalTitle{Foundations of Physics}}. 55:2.
  https://doi.org/{10.1007/s10701-024-00814-1}

\bibitem[Shepard(1968)]{Shepard68}
Shepard~RN. 1968. Cognitive psychology: {A} review of the book by {U.~Neisser}.
  {\JournalTitle{Amer. J. Psychol.}} 81:285--289.

\bibitem[Shepard and Chipman(1970)]{ShepardChipman70}
Shepard~RN, Chipman~S. 1970. {Second-order isomorphism of internal
  representations: Shapes of states}. {\JournalTitle{Cognitive Psychology}}.
  1:1--17.

\bibitem[Sinai(1959)]{Sinai59}
Sinai~YG. 1959. On the notion of entropy of a dynamical system.
  {\JournalTitle{Doklady of Russian Academy of Sciences}}. 124:768--771.

\bibitem[Smart(1959)]{Smart59}
Smart~JJC. 1959. Sensations and brain processes. {\JournalTitle{Philosophical
  Review}}. 68:141--156.

\bibitem[Smart(2004{\natexlab{a}})]{Smart04}
Smart~JJC. 2004{\natexlab{a}}. Consciousness and awareness.
  {\JournalTitle{Journal of Consciousness Studies}}. 11:41--50.

\bibitem[Smart(2004{\natexlab{b}})]{Smart04a}
Smart~JJC. 2004{\natexlab{b}}. The identity theory of mind. In: Zalta~EN,
  editor. The {S}tanford {E}ncyclopedia of {P}hilosophy. Available online at
  \url{http://plato.stanford.edu/archives/fall2004/entries/mind-identity/}.
  \url{http://plato.stanford.edu/archives/fall2004/entries/mind-identity/}

\bibitem[Solms and Friston(2018)]{SolmsFriston18}
Solms~M, Friston~K. 2018. How and why consciousness arises: some considerations
  from physics and physiology. {\JournalTitle{Journal of Consciousness
  Studies}}. 25(5-6):202--238.

\bibitem[Sperry(1969)]{Sperry69}
Sperry~RW. 1969. A modified concept of consciousness.
  {\JournalTitle{Psychological Review}}. 76:532--536.

\bibitem[Tacheny(2026)]{Tacheny26}
Tacheny~N. 2026. Geometric dynamics of agentic loops in large language models:
  Trajectories, attractors and dynamical regimes in semantic space.
  \url{https://arxiv.org/abs/2512.10350v5}

\bibitem[Tagkopoulos et~al.(2008)]{TagkopoulosEtAl08}
Tagkopoulos~I, Liu~YC, Tavazoie~S. 2008. Predictive behavior within microbial
  genetic networks. {\JournalTitle{Science}}. 320:1313--1317.
  https://doi.org/{10.1126/science.1154456}

\bibitem[Tsuchiya and Saigo(2021)]{TsuchiyaSaigo21}
Tsuchiya~N, Saigo~H. 2021. A relational approach to consciousness: categories
  of level and contents of consciousness. {\JournalTitle{Neuroscience of
  Consciousness}}. 2021(2):niab034. https://doi.org/{10.1093/nc/niab034}

\bibitem[{Van de Cruys}(2017)]{vandeCruys17}
{Van de Cruys}~S. 2017. Affective value in the predictive mind. In:
  Metzinger~T, Wiese~W, editors. Philosophy and predictive processing. MIND
  Group. chap.~24

\bibitem[{VanRullen}(2026)]{VanRullen26}
{VanRullen}~R. 2026. {AI} consciousness and existential risk.
  {\JournalTitle{Journal of Artificial Intelligence and Consciousness}}:1--19.
  https://doi.org/{10.1142/S2705078526500049}

\bibitem[Walters(2018)]{Walters18}
Walters~ET. 2018. Defining pain and painful sentience in animals.
  {\JournalTitle{Animal Sentience}}. 21:14.
  https://doi.org/{10.51291/2377-7478.1360}

\bibitem[Whyte et~al.(2026)]{HohwyEtAl26}
Whyte~CJ et~al. 2026. On the minimal theory of consciousness implicit in active
  inference. {\JournalTitle{Physics of Life Reviews}}. 56:4--28.
  https://doi.org/{10.1016/j.plrev.2025.11.002}

\bibitem[Zahavi(2018)]{Zahavi18}
Zahavi~A. 2018. Animal communication: The handicap principle. In: Callan~H,
  editor. The international encyclopedia of anthropology. John Wiley \& Sons

\bibitem[Zahavi and Zahavi(1997)]{Zahavi97}
Zahavi~A, Zahavi~A. 1997. The handicap principle: A missing piece of darwin's
  puzzle. Oxford University Press.

\bibitem[Zhang et~al.(2026)]{ZhangEtAl26}
Zhang~Y, Dong~Q, Li~M. 2026. Latent trajectory dynamics in large language
  models: A manifold evolution framework with empirical validation.
  \url{https://arxiv.org/abs/2505.20340}

\end{thebibliography}

\end{document}